# Photonic Flow Matching

*Nanxing Chen,[1,2,3,8#] Fenglei Wang,[1,2,#] Shuo Wang,[1,2,8#] Jingtian Hu,*[1,2,#] Yuxiang Sun,[1,2,4] Chuang Yang,[1,2] Geyang Qu,[1,2,8] Xuan Yu,[1,2] Jianyi Li,[3] Jie Zhang,[3] Qingbo Yang,[3] Kairui Cao,*[3] Jun Guan,[4] Shengjie Wang,[5] Chaoran Huang,[6] Yubin Fan,[7] and Qinghai Song*[1,2]*

[1]Ministry of Industry and Information Technology Key Lab of Micro-Nano Optoelectronic Information System, Harbin Institute of Technology (Shenzhen), Shenzhen 518055, Guangdong, P. R. China

[2]Guangdong Provincial Key Laboratory of Semiconductor Optoelectronic Materials and Intelligent Photonic Systems, Harbin Institute of Technology (Shenzhen), Shenzhen 518055, Guangdong, P. R. China

[3]National Key Laboratory of Laser Spatial Information, School of Astronautics, Harbin Institute of Technology, Harbin 150001, Heilongjiang, P. R. China

[4]School of Science and Engineering, The Chinese University of Hong Kong (Shenzhen), Shenzhen, Guangdong, 518172, P. R. China

[5]New York University Shanghai, Shanghai 200124, P. R. China

[6]Department of Electronic Engineering, The Chinese University of Hong Kong, Shatin, Hong Kong SAR, P. R. China

[7]Pengcheng Laboratory, Shenzhen, 518055, China

[8]Photonic Intelligence Ltd., Shenzhen 518055, Guangdong, P. R. China

* hujingtian@hit.edu.cn, cao-kairui@hotmail.com, qinghai.song@hit.edu.cn

[#] equal contribution

# Abstract

Generative artificial intelligence is transforming visual content creation, yet state-of-the-art models remain limited by slow, iterative sampling and the substantial computational demands of electronic hardware. Although photonic accelerators have been demonstrated, existing approaches largely use optics to accelerate conventional models rather than exploiting light propagation to redefine the generative process. This paper demonstrates photonic flow matching that overcomes these constraints by recasting generative models in the language of wave optics for massive acceleration of image generation. The physics-guided framework replaces iterative numerical transport with analytically controlled free-space propagation, enabling high-quality image synthesis in a single pass of light through a dynamically programmed diffractive processor. We experimentally realized this optoelectronic generation platform based on a lightweight digital frontend and a series of dynamically programmed optical surfaces, demonstrating image generation with unprecedented quality across diverse styles including MNIST, CIFAR-10, realistic images, and modern artworks. Compared with existing approaches, photonic flow matching reduces sampling steps by ~1000-fold and improves generation performance by ~10-fold. Overall, this work establishes a route to fast, high-quality image generation by unifying generative modelling with the physics of light propagation, demonstrating how physical principles can redefine artificial intelligence.

# 1. Introduction

Generative AI has become the core enabler for content creation,[1,2] scientific design,[3-5] and human-machine interaction,[6,7] where visual synthesis is one of its most fundamental and prevalent applications.[1,8-14] Earlier paradigms, including generative adversarial networks (GANs), variational autoencoders, and diffusion models, have established powerful routes to generation but face distinct limitations: GANs can suffer from unstable adversarial optimization and mode collapse, variational autoencoders often lose high-frequency detail through latent compression, and diffusion models achieve high fidelity through a large number (up to ~1000) of time-consuming denoising steps.[15-19] Flow matching has emerged as an attractive generative paradigm since it replaces stochastic denoising with deterministic probability transport (with ~10 times fewer iterations), learning smooth and reversible trajectories from a simple noise prior to the data distribution.[20-23] In this framework, generation is governed by a continuity equation:[24]

$$\frac{\partial}{\partial t} p_t(x) + div(p_t(x) v_t(x)) = 0 \tag{1}$$

where $t$ is a parameterized time variable for the transport, $p_t$ is the probability density, $x$ represents the data space of images, and the $v_t$ is the velocity field that determines the evolution of $p_t$ over time. This differential equation, however, cannot be solved in closed form because its velocity field lacks a deterministic analytical expression and must instead be estimated by a trained model during path establishment.[20-23,25] Therefore, such a generative process still involves iterations (e.g., 10-100 steps) of numerical integration using the continuity equation over discretized time intervals, where the estimator model must be queried at all steps to predict the velocity fields.[20,26] Insufficient temporal resolution (i.e., fewer iterations) causes numerical errors that distort the trajectory and degrade sample quality.[26] Although one-step generators can be obtained via model distillation[25,27-29] or mean-velocity prediction,[26] these methods substantially increase training complexity and can incur a noticeable loss in fidelity. Generative processes with accurate, deterministic trajectories are still lacking but critical for iteration-free image generation.

Free-space optical neural networks are bringing tremendous opportunities to accelerate AI systems by performing computations through light propagation and light-matter interactions.[29-39] For building efficient generative models, these analog processors are valuable because (1) they exhibit inherent advantages in speed and massive parallelism,[30,31] and (2) the physical principles of light propagation inspire innovative AI models.[32-37] However, most optical generative systems reported so far have treated photonic processors as hardware substitutes within existing electronic paradigms (e.g., a denoising module in diffusion models).[30,38-42] Although such designs can accelerate parts of the computational pipeline, they do not alter the underlying generative mechanism and inevitably inherit the limitations of the original electronic models, including iterative sampling, restricted model expressivity, and reduced generative fidelity.[38-41]

Here we show massively accelerated visual content generation by photonic flow matching (PFM). This physics-native paradigm for generative AI achieves unprecedented performance by aligning neural-network theory with the physics of free-space optical computing. By reformulating the continuity equation (Equation 1) with wave-optics principles, we replaced the mass transport process with the axial flow of optical intensity during free-space propagation, where the optical analog of the velocity fields represented by the wavefront phase could be precisely described by scalar diffraction theory. Such reformulation enabled rapid optical image generation using successive phase-tuning layers that performed multi-step velocity-field modulation within one pass of light propagation through the device. This generation process was free from numerical integration and achieved trajectory matching without discrete errors, thereby ensuring accuracy and fidelity. Benchmark tests show that PFM was ~1000-fold faster and achieved ~10-fold higher generation quality than state-of-the-art optoelectronic generative models, while accurately reproducing distributions from MNIST,[43] Fashion-MNIST,[44] and CIFAR-10.[45] We further experimentally showcased the creation of large images with rich information in the style of real-world photos and modern artworks, with performance approaching that of leading electronic text-to-image models such as SDXL-Turbo (with 3.5B parameters). Overall, our work represents a major breakthrough towards the convergence of physics and neural-network architecture for next-generation AI technology with unparalleled versatility and efficiency.

# 2. Results

## 2.1 Photonic flow matching framework

**Figure 1a** shows an overview of our PFM platform that achieves rapid, single-pass visual content generation through a hybrid optoelectronic computing process. Starting from a text description of the desired content, a frozen text encoder produced a vector embedding that was concatenated with noise and fed into the PFM model for conditional image generation. Based on this text embedding, the digital frontend of the PFM initialized a physical velocity field as an optical wavefront with encoded phase distribution. Then, a diffractive network with dynamic phase-tuning layers (following a nonlinear encoding principle) further performed a multi-stage velocity-field modulation in free space to evolve the optical probability distribution towards the target image. This single-pass process realized high-fidelity image generation with latencies as low as 1.7 ms (recorded by a timer in the simulation) through acceleration by physics-driven photonic computing.

**Figure 1b** compares our one-pass PFM framework with conventional flow matching systems.[20,22,23] Because the probability-density evolution following Equation 1 does not have a deterministic form of velocity field, flow matching must perform iterations of velocity-field prediction and numerical integration (e.g., Euler method) to map conditional noise to the target image distribution.[20,46-53] In contrast, the reformulated flow-matching framework established the generation path through a single-pass free-space wavefront propagation of the optical wavefront to bypass the abovementioned time-consuming iterations (**Figure 1b**, right). The detailed derivation of PFM from the flow matching theory is provided in **Supplementary Note 1**. Briefly, the continuity equation described by Equation 1 was transformed into the transport of a complex optical wavefunction $u(\mathbf{r}, z) = \sqrt{I(\mathbf{r}, z)}e^{i\varphi(\mathbf{r},z)}$ along the axial coordinate $z$ axis following:

$$\frac{\partial}{\partial z_l} I_{z_l}(\mathbf{r}) + \frac{1}{k} div(I_{z_l}(\mathbf{r})\nabla_{\perp}\varphi_l(\mathbf{r})) = 0 \tag{2}$$

where $I_{z_l}(\mathbf{r})$ represented the normalization intensity distribution along the propagation distance $z_l$, $\frac{1}{k}\nabla_{\perp}\varphi_l(\mathbf{r}) = v_l(\mathbf{r})$ was the phase gradient that scaled with the velocity field, $\varphi_l(\mathbf{r})$ was the phase distribution, $\boldsymbol{r} = (x, y)$ was the distribution of the light field in the *x-y* plane, and $z_l$ indicated the propagation distance between diffractive layers. Different from Equation 1, the spatial evolution of $I_{z_l}(\mathbf{r})$ along $z_l$ could be computed from $I_{z_{l-1}}(\mathbf{r})$ and $\varphi_{l-1}(\mathbf{r})$ using a quasi-closed-form solution based on the angular spectrum method.[54,55] Therefore, the entire optical generation of PFM from the initial phase/velocity fields to the output images could be modeled as a single-pass process while maintaining consistency with the continuity constraint of conventional flow matching. Such a process was realized by an optoelectronic computing platform consisting of a digital frontend that generated the initial wavefront profiles (i.e., velocity fields) and a diffractive network that modulated the phase profile $v_l(\mathbf{r})$ at a series of predetermined axial positions $z_l$. Importantly, to ensure that the accurate transport paths were established towards distinct target probability distributions (i.e., images to generate), the phase-modulation patterns of diffractive layers were dynamically programmed by a progressive nonlinear encoding based on the initial velocity $v_0(\mathbf{r})$ to $v_l(\mathbf{r})$ (see **Supplementary Note 2**).

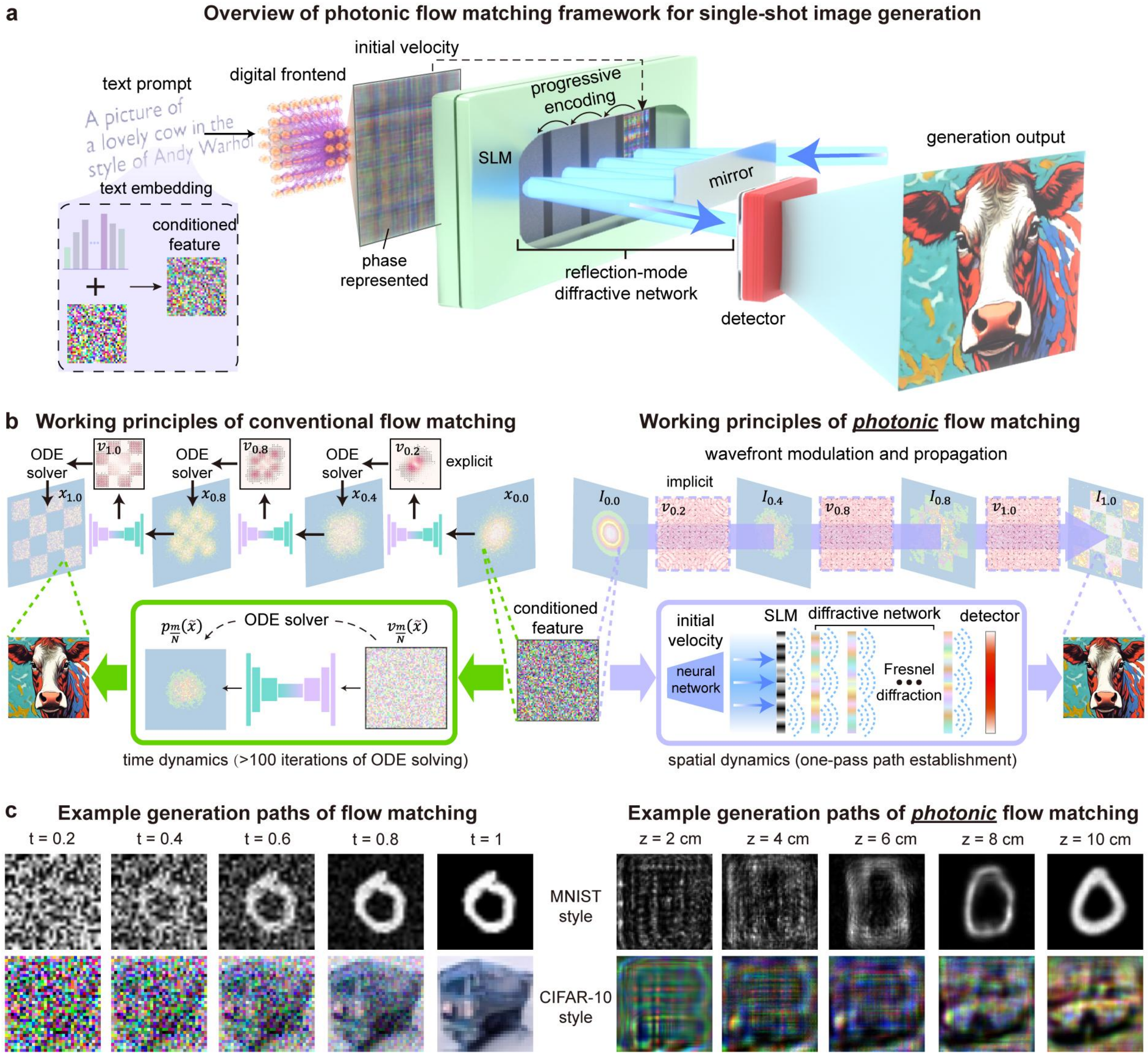

**Figure 1: Visual content generation using an optoelectronic generative model based on photonic flow matching (PFM).** (**a**) Scheme showing the PFM-based optoelectronic platform for single-shot image generation by a digital frontend that initializes the phase-encoded velocity field and a diffractive network that modulates the optically represented velocity field towards image generation. (**b**) Comparison between the fundamental principles of (left) conventional flow matching that requires multiple iterations of numerical integration of velocity fields and (right) PFM that achieves image generation within a single pass of light transmission through the diffractive network. (**c**) Snapshots during the image generation processes of (left) conventional and (right) photonic flow matching.

**Figure 1c** shows examples of the image generation trajectories of PFM in comparison with the conventional flow matching. In contrast to the iterative velocity integration process of flow matching, PFM gradually evolved the initial speckle-like wavefront patterns into the images following target distributions by successive diffractive layers for both MNIST-style handwritten digits and CIFAR-10 style images. The fact that intermediate images of PFM exhibited speckle patterns instead of noise pixels indicated the smoothness of this physically constrained trajectory, possibly because Fresnel/angular-spectrum operators were inherently low-pass filters that suppressed noise-like features[54]. Importantly, although PFM still involves multi-step velocity modulations, the generation process along the photonic trajectory occurred on nanosecond timescales, which was only limited by the propagation time through the centimeter-scale optical path length of the device. Thus, the PFM exhibited tremendous speed advantages over conventional flow matching while effectively avoiding discretization errors.

## 2.2 Benchmark tests for photonic flow matching

We first evaluated the performance of our PFM model on text-conditioned image generation tasks using standard datasets, including MNIST,[43] Fashion-MNIST,[44] and CIFAR-10.[45] **Figure 2a** depicts the architecture and training pipeline of the PFM for operation at a visible wavelength $\lambda$ = 635 nm. Text embeddings and noise seeds were prepared with the text encoder and a linear noise scheduler. The PFM model consisted of a digital frontend (a transformer[26] model for MNIST and Fashion-MNIST or a U-Net[8] model for CIFAR-10) to initialize the optically encoded velocity field and an optical neural network with three reflection-mode diffractive layers (each with 350 × 350 units) to modulate the fields towards target image contents. The architectures for the digital frontend and the diffractive network with nonlinear encoding are elaborated in **Supplementary Notes 3-4**. During training, the noise scheduler perturbed clean images from the benchmark dataset to varying degradation levels while embedding the corresponding labeled text (e.g., “dog”) using the text encoder. By fusing the text embedding with the noise image to form the initial phase/velocity field, the PFM model evaluated the image-generation output using an *in-silico* forward model based on off-axis angular spectrum method and was optimized by minimizing the loss between this output and the target image (see **Methods** section for details). During the inference stage, the diffractive network of PFM was physically realized as a reflection-mode configuration by pairing an SLM with a mirror (**Supplementary Note 5**), which established the image-generation trajectory in the optical domain. Limited by the number of active units on our SLM, we divided the SLM panel into four active regions (i.e., each with 700 by 700 units), where the first region loaded the initialized phases from the digital frontend and the remaining regions were actively programmed to implement the three nonlinearly encoded diffractive layers for optical velocity-field modulation.

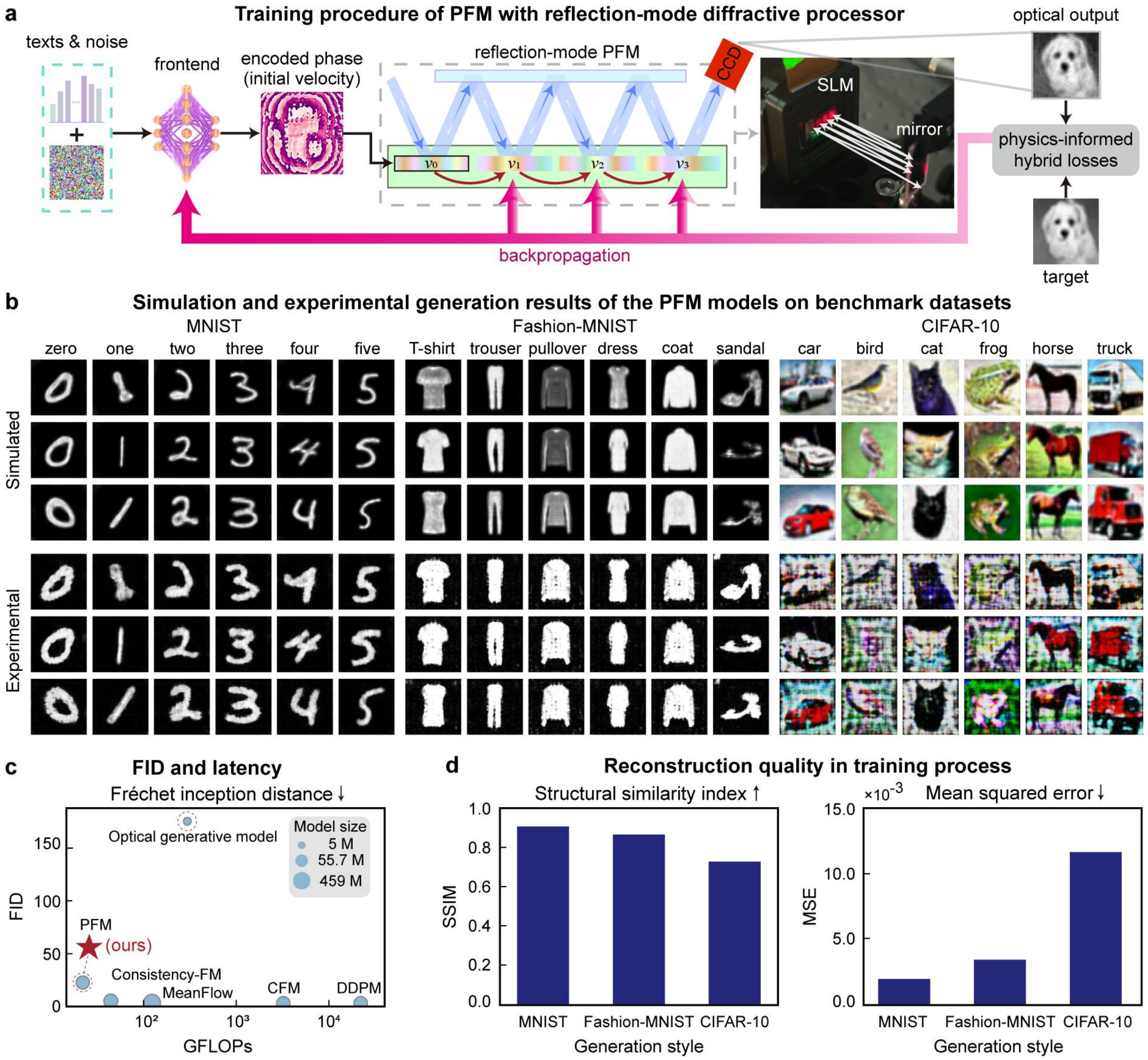

**Figure 2: Benchmark tests for the PFM model with standard datasets.** (**a**) Joint training framework of PFM consisting of a digital frontend and the diffractive network (multi-stage velocity modulators and an analytic free-space propagator) using a hybrid loss function comparing the generation results and the clean sample. (**b**) Example numerical and experimental image generation results following the distributions of benchmark datasets including MNIST handwritten digits, Fashion-MNIST items, and CIFAR-10 multi-colored objects. (**c**) Comparison between PFM and existing electronic[8, 20, 25, 26] and optical generative models[40] in terms of model size (the number of parameters of the digital models), model floating-point operations (GFLOPs), and generation quality (quantified by FID). (**d**) Quantitative analysis of the image-generation fidelity using MSE and SSIM metrics. The multi-colored images in (b) were synthesized by stacking the RGB color channels, which were generated separately.

**Figure 2b** shows our simulated and experimental results from the trained PFMs in image generation tasks following numerous standard datasets (see **Supplementary Note 6** for more generation results). For these inference tasks, class keywords describing the target (e.g., “one”, “sandal”, “car”) were embedded by the frozen text encoder and fused with the noise in the digital frontend to produce the wavefront that represented the initial velocity field. The wavefront carrying semantic information was then processed by a dynamically encoded diffractive network (see **Supplementary Note 7**) that conducted multiple velocity-field modulations within one pass of light propagation through the device. For multi-colored images in CIFAR-10, RGB images were obtained by compositing three independently synthesized channels (i.e., a simple stacking of three phase-encoded fields). Compared with the original datasets, the experimentally captured images exhibited excellent consistency with simulation results in terms of style and diversity for all 3 datasets (see **Supplementary Note 8** for further quantitative comparison), validating the feasibility of the PFM as a powerful platform for rapid optoelectronic generative models. Nevertheless, minor artifacts arose from the higher-order diffraction modes of the liquid-crystal gratings of the SLM and the crosstalk accumulated during the off-axis propagation through the reflective diffractive network. Additional discrepancies possibly arose from diffraction-induced speckles in the coherent laser source as well as the misalignment between the mirror and the SLM.

**Figure 2c** further provides a quantitative analysis of PFM using the Fréchet inception distance (FID) and latency in comparison with state-of-the-art (opto-)electronic models. Remarkably, our optical formulation achieved ~10× lower FID than previous optical generative systems[38,40] under comparable settings (i.e., model size of digital frontends), while reducing the number of samples by a factor of up to 1000 times.[40] This prominent advantage articulated the advantage of our PFM that aligned the mathematics of flow matching with the physics of free-space optical computing. Compared with electronic models such as conditional flow matching and denoising diffusion probabilistic models,[8,20,25,26] PFM that replaced explicit temporal velocity sampling with implicit spatial velocity encoding achieved single-pass generation using photonic computation, resulting in a ~100-fold speedup while maintaining comparable FID (**see Supplementary Table 1**). **Figure 2d** shows the image generation quality of the model during inference quantified using the structure similarity index measure (SSIM) and mean squared error (MSE), with the best scores being 0.912 and $2 \times 10^{-3}$, respectively. We also verified that the performance of our PFM degraded quickly upon reduction in the depth of the diffractive network, showing consistency with the vanilla flow matching model when the number of denoising/integration steps decreased (**Supplementary Note 9**). Notably, the digital frontend can be reduced to as small as 0.35M parameters with a moderate compromise in generation quality, achieving a latency as low as 1.09 ms (see **Supplementary**

**Note 10** for quantifications). These demonstrations fully justified the potential of PFM for deployment on portable edge devices.

## 2.3 Ablation studies of PFM modules

To evaluate the contribution of critical components (including progressive nonlinear encoding of the diffractive layers, digital initialization of photonic velocity fields, and modulation of velocity fields) to the overall performance of PFM in **Figure 2**, by removing or modifying them one at a time. For all cases, the ablated models were retrained before testing to form a fair comparison with the complete PFM model. **Figure 3a** shows the comparable inference results of the PFM models without progressive nonlinear encoding, where the photonic flow collapses to a fixed vector field. For generation tasks of simple images dominated by low spatial frequencies (such as MNIST and Fashion-MNIST), the model without nonlinear encoding retained performance close to the original PFM (shown in **Figure 2**). For challenging tasks such as CIFAR-10, however, the PFM without nonlinear encoding produced severely blurred samples with degraded color representations and artifacts. This compromised performance validated that treating a task-optimized static phase surface as an analog of neural weights, while neglecting the need to match the underlying physical velocity field, is insufficient.

We then proceeded to demonstrate that multiple velocity modulations in space are crucial for photonic flows to form target images. **Figure 3b** further shows the performance of the ablated PFM model with the entire diffractive network removed. With only the initial velocity field generated by the digital frontend, the PFM model degenerated into a holographic display model,[56-62] and the generated images exhibited clearly corrupted features, such as unwanted fringes and blurriness, across all three benchmark datasets, particularly in the more complex Fashion-MNIST and CIFAR-10 images. Therefore, the in-path modulation of velocity fields via the spatial dynamics of light propagation and transmission through the diffractive network played a crucial role in PFM, in consistency with our theoretical derivation (Supplementary Note 1). **Figure 3c** shows the representative generation results of the retrained PFM models without the precise initial velocity fields by removing the digital frontend. In this case, the diffractive network, which directly processed the conditioned noise input, could not produce meaningful results without an accurate initial velocity field, and the full computational burden was shifted to the discrete in-path phase modulations. Because the spacing between modulation planes was relatively large, the intermediate fields were dominated by speckles, which substantially increased the difficulty of matching the photonic flow velocity to the target trajectory. Detailed evaluations of the generative performance of different ablation experiments are illustrated in **Supplementary Note 11**. In addition, the diffractive processor alone contained only 367,500 trainable parameters, which was insufficient for the image generation task. Current experimental results demonstrate that, owing to inherent physical constraints that preclude the placement of a sufficient number of modulation planes along the propagation path of PFM, the use of a digital frontend to generate the initial velocity field remains a practically effective and robust solution for PFM. **Supplementary Note 12** provides a more comprehensive set of comparisons, and **Supplementary Note 13** visualizes the transverse evolution of the photonic flow under different architectures. **Supplementary Note 14** demonstrates that all-optical PFM can still achieve generation on simple tasks such as checkerboards and Riemann spheres with limited modulation counts, laying the foundation for future development of complex all-optical generative models.

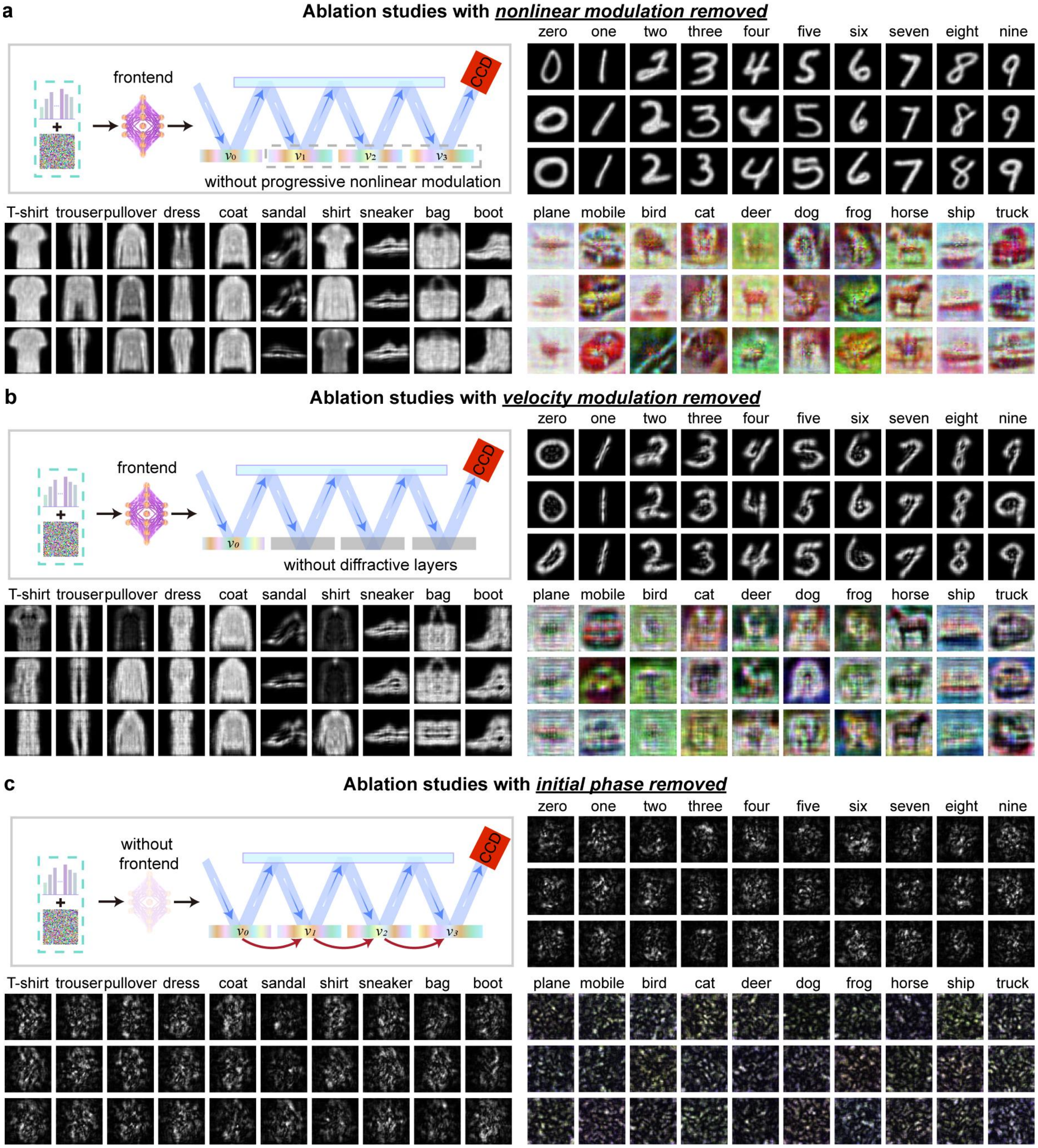

**Figure 3: Ablation studies for PFM models.** Architecture (upper left) and representative image outputs following the distributions of benchmark datasets including MNIST (upper right), Fashion-MNIST (lower left) and CIFAR-10 (lower right) by (**a**) Without the nonlinear encoding removed, PFM models only had fixed velocity modulation, (**b**) PFM models with the diffractive processor removed, retaining only the initial velocity field, and (**c**) Removing the digital frontend of PFM models, i.e., without an encoder for generating the initial velocity field.

## 2.4 High-resolution image generation from long text descriptions

We further demonstrated PFM-based generation of both realistic and modern-art imagery from long textual prompts, marking a substantial step toward a mature AI art generator. We used SDXL-Turbo[63] to generate datasets for describing the semantics of the real-world and modern art. Then, we trained PFM using the generated data (see **Supplementary Note 15** for training and network design). **Figure 4a** presents real-world style monochromatic and multi-colored generation results conditioned on compositional descriptions, such as “a red apple on a white ceramic plate, soft natural daylight, high detail”, demonstrating strong potential for real-world semantics. These simulation results highlight the ability of our model to capture fine visual detail and point to potential for high-throughput content creation (electronic calculations could be completed in 18 ms to generate 700×700 pixels). **Figure 4b** further presents PFM-based artistic content creation across diverse subjects (e.g., animals, vehicles, & buildings) following the styles of modern art. Although minor pixel-level discontinuities were observed, the overall images exhibited excellent quality, which verified that the optical approach of velocity field modulation in PFM maintained accurate transport of probability density. Additional image-generation results of high-resolution samples are provided in **Supplementary Note 16**. Importantly, the digital frontend (~100 M parameters) could be scaled down to as few as 5.7 M parameters for deployments in portable systems (**Supplementary Note 17**). The latency for this lightweight digital frontend was reduced to 4.36 ms per image on a consumer graphics processing unit. These results confirmed that our optoelectronic generator could understand and reproduce the complex, abstract attributes that defined real-world objects and artistic genres within the physics-driven computing platform.

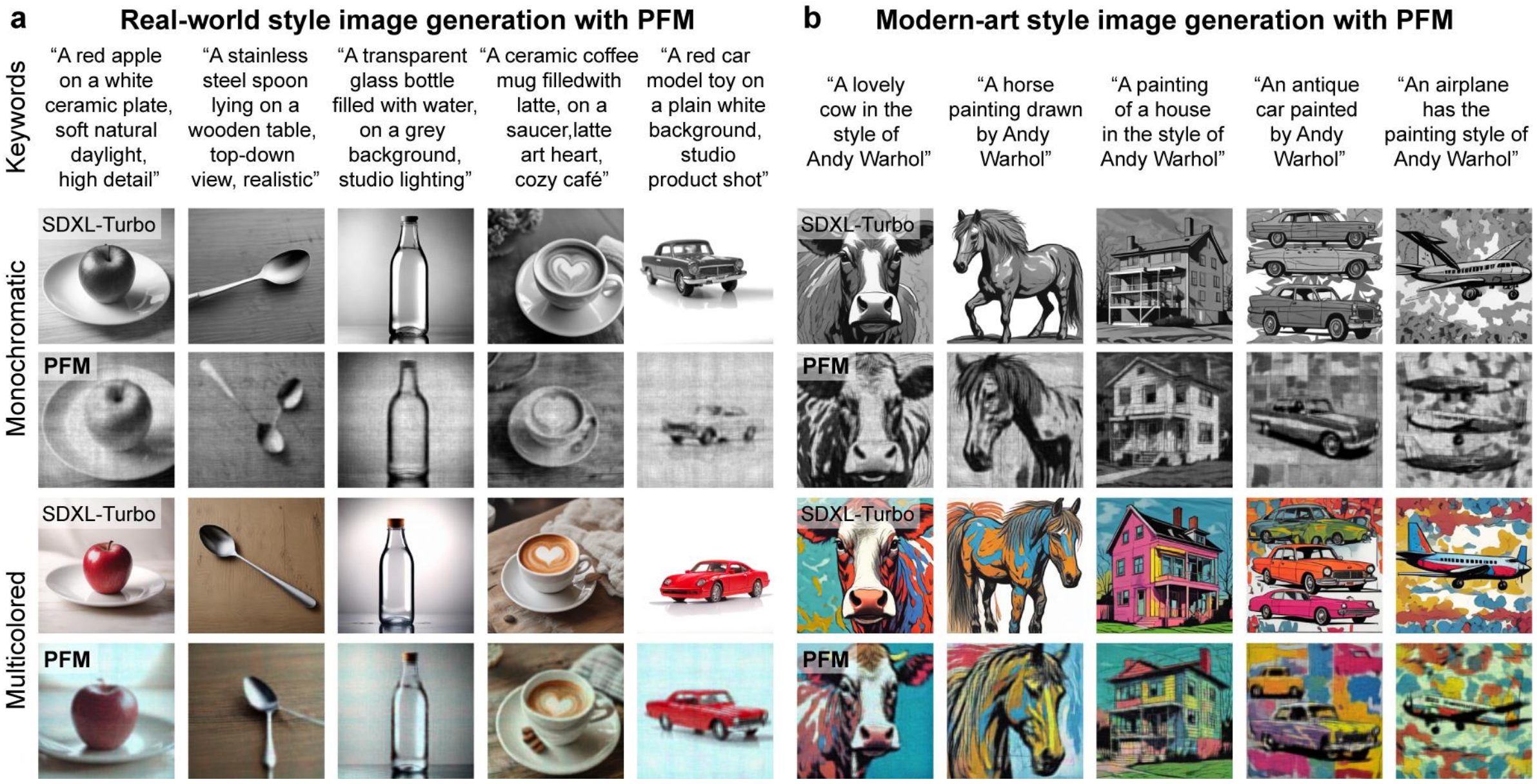

**Figure 4: Dialogue-scale optoelectronic image generation.** Generation of high-resolution images from (**a**) free-form real-world language descriptions and (**b**) in the style of modern art. The PFM models in (a) and (b) were trained via knowledge transfer from SDXL-Turbo, enabling parsing of long-form prompts and high-fidelity, high-resolution visual synthesis under both realistic and artistic semantics.

## 2.5 Experimental demonstration of PFM for snapshot content creation

We proceeded to validate the optoelectronic generation of high-resolution (700×700) images in experimental demonstrations. **Figure 5a** shows the optical layout and device configuration we used to experimentally implement the PFM architecture. To realize uniform illumination, we used a spatially filtered coherent monochromatic beam as the input (incidence angle ~3.612°). The beam with circular cross-section was reshaped by a square aperture and illuminated the first SLM region (1000 × 1400 units spanning 3.6 mm × 5.04 mm) designated to load the optical phase profile that represented the initial velocity field. Then, two diffractive layers (each consisting of 1000 × 1400 units of 3.6 μm × 3.6 μm) loaded on the same SLM panel processed the optical velocity field within a reflective configuration to form the target image, which was captured by a complementary metal oxide semiconductor detector (see **Methods** for details of the experiment). **Figure 5b** shows the experimentally recorded monochromatic and multi-colored images generated by the PFM in both real-world and modern-art styles. Monochromatic samples were generated using a single pass of light illumination ($\lambda$ = 635 nm) and re-visualized via grayscale conversion, while multi-colored samples were composited from three monochromatic frames that as R, G, and B channels, respectively. The experimentally captured images closely matched the simulated PFM outputs (as shown by Figure 4) with only minor discrepancies due to deviations of the experimental setup from ideal simulated conditions. In particular, the target images in this experimental test contained semantically rich content with substantially high-frequency features that were vulnerable to hardware non-idealities ranging from the coherence-induced noise from the light source and the limited bit depth (8 bit) of our SLM to the grating effects amplified by the reflection-mode configuration and aberrations introduced by the lens assemblies. Together, these factors induced speckle-like artifacts that disproportionately suppressed high-frequency information and were difficult to quantify under idealized propagation models. These issues could be potentially tackled by incorporating the hardware into training via a differentiable forward model[64] or adoption of transmissive diffractive layers.[65] Additional results of PFM-based image generation of large images in experiment measurements are provided in **Supplementary Notes 18-19**. Overall, these results fully validated the capability of the PFM as a physics-driven optoelectronic framework for realizing fast, iteration-free image generation.

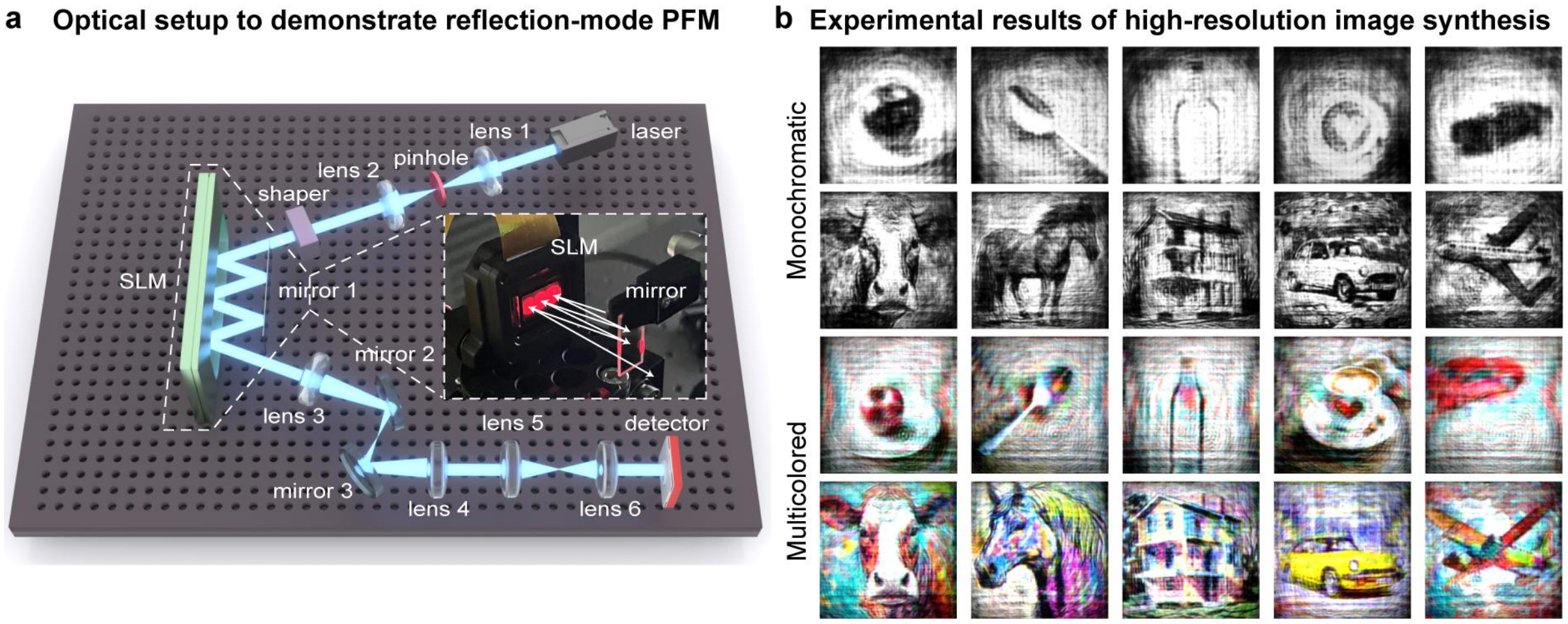

**Figure 5: Experimental high-resolution monochromatic and multi-colored generation with the PFM optoelectronic generator.** (**a**) Conceptual optical layout of the high-resolution PFM system. (**b**) Experimental results for monochrome and multi-colored synthesis. The setup applied three stages of velocity modulation to the incident field and relayed the output through two $4f$ systems for horizontal detection. The recorded outputs include both monochrome fields and RGB composites, where multi-colored images were obtained by capturing three monochromatic frames and fusing them into the R, G, and B channels.

# Discussion

We demonstrated a photonic reformulation of flow matching that enabled rapid visual content generation with unprecedented reductions in sampling time while preserving high image fidelity. This superiority of the approach arose from the close convergence between the algorithmic structure of generative AI and the underlying physics of free-space optical computing. Importantly, this physics-driven paradigm overcame the inherent limitation of existing optoelectronic models, where optical processors were merely plug-in accelerators in the generative process because an optics-native framework was absent. We showcased the capabilities of PFM through the generation of large multi-colored images following the styles of realistic photos and modern art, which verified its versatility and enormous potential for high-throughput generation of images and videos. The method can redefine the development of generative AI by inspiring innovative architectures for AI models that simultaneously achieve extraordinary processing speed and excellent performance, with particular relevance to edge visual systems, embodied agents, and general-purpose AI platforms.

# METHODS

## Digital initialization of the velocity field by phase encoding of the optical wavefront

Single-pass optoelectronic image generation in diffractive space was realized by PFM with (1) encoding the text-embedded vector from the contrastive language-image pre-training (CLIP) model[66] and the noise distribution into a phase profile of a 2D optical wavefront (i.e., the initial velocity field) using a digital frontend, and (2) the velocity field of the optical representation is modulated by a dynamically programmed diffractive network (see the next section for details). The digital front end of PFM adopts a diffusion transformer[67] (DiT) for MNIST and Fashion-MNIST, or a U-Net architecture[1] for CIFAR-10. DiT consists of multiple transformers and patchify, while U-Net consists of residual blocks[68] and transformer[69] blocks augmented with cross-attention[1] (see **Supplementary Notes 20 and 21** for details of the network). For the DiT model, the noisy image (noise) needs to be patchified to tokens, and then combined with cosine position encoding, time, and conditional embedding, which are input into the transformer structure. After several stacks, the tokens were finally restored to the original image size by unpatchifying. The encoded initial velocity field was input into the diffractive processor of PFM to realize the generation of the image in space. For the PFM using the U-Net model as the digital frontend, starting from the encoding/down-sampling process, the residual block at the very top level accepted the noise images and its output was input into the transformer block at the same level together with a copy of the text-embedded vector. The output of the transformer block was then input into the residual block at the next level of the U-Net, and the output was again processed by the corresponding transformer block with a copy of the text-embedded vector. This encoding process was repeated until the bottleneck of the U-Net was reached. In the up-sampling/decoding process, the residual block fused the inputs from the previous block with the output of the transformer block on the encoding branch (connected by a skip link) into the feature maps, which served as the input to the transformer block on the same level of the decoding branch, together with a copy of the text-embedded vectors. The output of the transformer block was then sent to the residual block on the upper level. The decoding process was repeated until the last transformer block generated the initial velocity field (i.e., the encoded phase profile), which was then processed by the photonic part of the PFM (the diffractive network) for free-space image generation.

## Forward-propagation model of diffractive networks in photonic flow matching

The free-space optical processor (i.e., a diffractive network with nonlinear encoding) of our PFM consisted of $L$ reflective diffractive layers. The initial velocity 2D $v_0(\mathbf{r})$ was represented by the encoded phase profile of the wavefront (i.e., complex electromagnetic field), which served as the input of the network. The amplitude of initial optical fields was set to 1 for all models. Forward propagation of such electromagnetic field through the diffractive network was modeled as a combination of (1) free-space optical propagation between the $l^{th}$ and $(l + 1)^{th}$ network components (where $l = 0, 1, 2, . . . , L$) including the initial phase-encoded field ($l = 0$), the dynamic diffractive layers ($l = 2, . . . , L$) and the image plane ($l = L+1$), and (2) the modulation of the optical field by the reflective diffractive layers ($l = 1, . . . , L+1$), which functioned as the modulators of the velocity fields. The abovementioned propagation of the optical field in air was modeled by the off-axis angular spectrum method.[70] By the law of reflection, the tilted propagation, mirror reflection, and another tilted propagation of 2D complex optical field profile $u_l(\mathbf{r})$ between the $l^{th}$ and $(l+1)^{th}$ diffractive layer were equivalent to a single tilted-plane propagation an axial distance of $d$, which was modeled by the off-axis angular spectrum method:

$$P_{\boldsymbol{z_l}} u_l(\boldsymbol{r}) = \mathcal{F}^{-1}\{\mathcal{F}\{u_l(\mathbf{r})\}H(f_x, f_y; d; a, b)\} \tag{1}$$

where the operator $P_{\boldsymbol{z_l}}$ represented the free-space propagation, operator $\mathcal{F}$ ($\mathcal{F}^{-1}$) was the two-dimensional (inverse) Fourier transform, $a$ and $b$ denoted the translational displacements of the $l^{th}$ layer relative to the previous layer along the $x$ and $y$ directions, respectively, and $H(f_x, f_y; d; a, b)$ was the transfer function of the off-axis angular spectrum method:

$$H(f_x, f_y; d; a, b) = \begin{cases} 0, & {f_x}^2 + {f_y}^2 > \frac{1}{\lambda^2} \\ \exp\left[j2\pi(z_l\sqrt{\frac{1}{\lambda^2} - f_x^2 - f_y^2} + f_x a + f_y b)\right], & {f_x}^2 + {f_y}^2 \le \frac{1}{\lambda^2} \end{cases} \tag{2}$$

where $j = \sqrt{-1}$, $\lambda$ was the illumination wavelength, and $f_x$, $f_y$ were the spatial frequencies on the $x$-$y$ plane, orthogonal to the direction of the wave propagation.

The tuning of the optically defined velocity fields was realized by the transverse line integral, $\int v_l(\boldsymbol{r})d\boldsymbol{r}$, through phase-only modulation of the complex incident wave at the diffractive layers, which are programmed based on the input phase (i.e., initial velocity field). Mathematically, the complex transmittance of the $l^{th}$ diffractive layer was described by:

$$t_l(\mathbf{r}) = exp\big(j\varphi_l(\boldsymbol{r})\big) \tag{3}$$

where $\varphi_l(x, y)$ represented the spatially varied phase delay values of the diffractive features on the $l^{\text{th}}$ diffractive layer. The phase modulation $\varphi_l(\boldsymbol{r})$ of the $l^{th}$ diffractive layer was determined by two trainable parameters, $w_l(\boldsymbol{r})$ and $b_l(\boldsymbol{r})$ by

$$\varphi_l(\mathbf{r}) = w_l(\mathbf{r})\varphi_{l-1}(\mathbf{r}) + b_l(\mathbf{r}) \tag{4}$$

where, $\varphi_{l-1}(\mathbf{r})$ was the initial phase profile produced by the digital frontend when $l = 1$ or phase delay values of the previous diffract layer when $l > 1$. This equation can be rearranged as:

$$\varphi_l(\mathbf{r}) = \prod_{l=1}^{N} w_l\varphi_0(\mathbf{r}) + \sum_{l=1}^{N}\left(\prod\nolimits_{k=l+1}^{N} w_k\right)b_l \tag{5}$$

where, again, $\varphi_0(\mathbf{r})$ was the phase profile of the initial optical velocity field, i.e., $u_l(\boldsymbol{r})$. This implementation introduced a nonlinear relation between the initial velocity field and the output optical field $o(\boldsymbol{r})$ at the final output plane:

$$o(\mathbf{r}) = P_{\boldsymbol{z_{L+1,L+2}}} \left[ \prod_{l=1}^{L+1} t_l(\mathbf{r}) \cdot P_{\boldsymbol{z_{l-1,l}}} \right] i(\mathbf{r}) \tag{6}$$

where $z_{l-1,l}$ represented the axial distance between the $(l-1)^{th}$ and the $l^{th}$ layers, $i(\mathbf{r}) = u_0(\mathbf{r})$ was the input optical field in the *x-y* plane.

In simulations, PFM used a 3.6 $\mu m$ minimum lateral sampling pitch. Illumination was either monochromatic at 635 nm or tri-chromatic at 450, 532, and 635 nm. For field propagation, an off-axis plane wave with a $2.319°$ tilt phase sequentially illuminated four phase planes: the initial velocity was generated by the frontend and three jointly optimized free-space dynamic diffractive processors. The axial spacing between adjacent planes was 8 cm, and the distance from the last plane to the sensor was also 8 cm. To construct the initial velocity pattern, we applied sigmoid normalization and scaled by $2\pi$. The resulting initial-velocity plane had a physical size of $2.52\ mm \times 2.52\ mm$ with a sampling resolution of $700 \times 700$. Each dynamic diffractive plane contained 350 × 350 trainable features, which were up-sampled 2× in x and y to 700 × 700 to drive the SLM.

For benchmark-style generation, the initial phase produced by the frontend was up-sampled 10.94× to a resolution of 700 × 700, and the imaging-plane intensity was down-sampled 10.94× to $64 \times 64$ for loss computation. MNIST and Fashion-MNIST were generated under a 635 nm monochromatic field, whereas CIFAR-10 used RGB channels simulated at 635 nm, 532 nm, and 450 nm. For realistic and artistic image generation, the same 635/532/450 nm configuration was used, but the initial phase remained at its native 700 × 700 resolution without up-sampling, and losses were computed directly at the native imaging-plane resolution.

## Training procedures of PFM

For the image generation task, following each benchmark (MNIST,[43] Fashion-MNIST,[44] CIFAR-10[45]), we trained an independent PFM model to generate images from text prompts (the loss function curves in training processes are detailed in **Supplementary Note 22**). The clean samples from these datasets were used as the target output (the ground truth, identified by the end time $t = 1$ in a flow-matching process) for the PFM model. We curated class prompts per dataset: digits from “zero” to “nine” (MNIST); Fashion-MNIST items “T-shirt”, “trouser”, “pullover”, “dress”, “coat”, “sandal”, “shirt”, “sneaker”, “bag”, “ankle boot”; and CIFAR-10 objects “airplane”, “automobile”, “bird”, “cat”, “deer”, “dog”, “frog”, “horse”, “ship”, “truck”. To prepare inputs to the PFM for training, we first corrupted the clean images from the above datasets with a linear noise scheduler to obtain noisy observations at time $t = \varepsilon$, where $\varepsilon$ was a randomly generated number satisfying $0 < \varepsilon < 1$. Then, batches of these partially noisy image (noise)s were all up-sampled to $64 \times 64$ pixels, forming tensors of the shape $(n_{batch}, 1, 64, 64)$ for grayscale images such as MNIST and Fashion-MNIST and $(n_{batch}, 3, 64, 64)$ for multi-colored CIFAR-10 images. At the same time, a frozen, pretrained CLIP[66] encoder was used to produce the text embedding for each class label (e.g., “0”, “1”, …, “9” for MNIST), which corresponded to the above clean and degraded images, into vectors of shape $(n_{batch}, 512)$. This text-embedded vector, together with the corresponding partially degraded images, was input into the trainable digital frontends of the PFM models to generate the phase-encoded optical wavefront, i.e., the initial velocity field. The initialized velocity fields were processed by the trainable diffractive network of the PFM model, and the optical outputs were compared with the clean, ground-truth images to compute the losses, which were then used to update the weights in the PFM via backpropagation.

To develop a lightweight, small-sized PFM model for digital frontends under resource constraints, we used a pre-trained flow matching model as the teacher model and performed model transfer training on the MNIST and CIFAR-10 datasets. The teacher model and PFM shared the same input (text embeddings and noise) and output (clean images), totaling 40,000 noise-image pairing samples. For PFM training, we replace the teacher model with a lightweight text-conditioned U-Net (~4.7 M parameters) as the frontend (see **Supplementary Notes 23)**. This model operates on noise tensors and is conditioned on a continuous timestep $t$ and a 512-D text embedding to produce an initial phase, which was bilinearly up-sampled to $700 \times 700$ and passed through the dynamic diffractive stack. The optical output intensity is compared to the clean target to compute the loss, and gradients are updated for both the front end and the diffractive stages end-to-end.

For image generation over real-world and modern-art images, we pre-generated 2000 text-noise-image triplets using SDXL-Turbo[63] and trained the PFM model based on the synthetic dataset. Each triplet contained a long text prompt, a random noise map, and a clean image, with both noise and image at $512 \times 512$ resolution. The digital front end was a DiT[67] model (patch size = 2, input channels = 3, dimension = 768, depth = 12, heads = 12) and an up-sampling model (input channels = 3, 5 residual blocks, up-sampling, and GroupNorm), with a total of 100 million parameters. During training, the text embedding and the RGB noise tensor with $512 \times 512$ pixels were fused by the frontend to produce the grayscale initial phase with the same resolution, which was then bilinearly up-sampled to $700 \times 700$ to match the optical sampling (the graphs of loss function curves in the training process are illustrated in **Supplementary Note 24**). The PFM diffractive stack processed this phase-encoded wavefront to the imaging plane; the output intensity was compared against the clean target to form the loss, and gradients were back-propagated to update both the frontend and the diffractive parameters.

For the training of all PFM models, we adopted the Adam optimizer with a learning rate of $10^{-4}$ and a hybrid loss function that combined MSE, SSIM, and a regularization term for the diffraction efficiency (DE) of the optical module in the system. To balance optical constraints with visual fidelity, we optimized a hybrid physics-informed loss that coupled pixel-level perceptual terms with a DE regularization:

$$\mathcal{L}(\theta) = \min_{\theta} \{1 + \alpha \mathrm{MSE}(\mathcal{O}_{tgt}, s\mathcal{O}_{PFM}) - \beta \mathrm{SSIM}(\mathcal{O}_{tgt}, s\mathcal{O}_{PFM}) + \gamma \mathrm{DE}(i, \mathcal{O}_{PFM})\} \tag{7}$$

where $\mathcal{O}_{tgt}$, $\mathcal{O}_{PFM}$ and $i$ were the target images, generated images, and input irradiance, respectively; $s$ was a scaling factor, and $\alpha$, $\beta$, $\gamma$ were empirical weights.

## Experimental set-up

The light source employed in this experiment was a supercontinuum laser (model SC-PRO-M-PP) manufactured by Wuhan Yangtze Soton Laser Co., Ltd. Band-pass filtering of the source used 25.4 mm diameter filters from Shenzhen Lubon Optical Technology Co., Ltd. (LBTEK), centered at 635 ± 2 nm, 532 ± 2 nm, and 450 ± 2 nm with FWHM 10 ± 2 nm (MBF10 series). Spatial filtering employed an LBTEK PS1-20H precision pinhole with 20 $\mu m$ ± 2 $\mu m$ aperture. Flat mirrors were silver-coated on Borofloat 33 substrates (LBTEK PMR10-AG, $25.0 \times 36.0$ mm, 1 mm thick). For the reflection cavity, we used the same mirror specification in a $9.5 \times 20$ mm format. The experiment employed a phase-only-modulation SLM (model HDSLM360) manufactured by UPOLabs of Shanghai Realic Information Technology Co., Ltd. The SLM consisted of $3840 \times 2160$ active units with a pixel size of 3.6 $\mu m$. For all models, each diffractive unit/neuron was represented by a supercell of $2 \times 2$ SLM pixels, forming an equivalent neuron size of $7.2 \times 7.2\ \mu m$. In the benchmark datasets generation, the panel of the SLM was divided into 4 consecutive square-shaped modulation regions (each with $350 \times 350$ diffractive neurons), which were programmed to load the phase distributions to represent the initial velocity fields $\varphi_0(\mathbf{r})$ and the three diffractive layers $\phi_l(\boldsymbol{r})$ ($l = 1, 2, 3$), respectively. A margin of 0.72 mm, where the SLM pixels were inactive, was placed between the 4 active regions to avoid crosstalk. The reflective mirror was placed in parallel with the SLM surface at a distance of 4 cm to form the reflection-mode diffractive network of the PFM model. For image generation, a uniform light spot with a 10 mm diameter was illuminated on the first active SLM region with an incidental angle of $\sim 2.319°$ to read the initial velocity field, which was then processed optically by a combination of free-space propagation, mirror reflection, and phase tuning. In the high-resolution generation tasks, the panel of the SLM was divided into 3 consecutive modulation regions with $500 \times 7000$ diffractive neurons, which are programmed to load the phase distributions to represent the initial velocity fields $\varphi_0(\mathbf{r})$ and the two diffractive layers $\phi_l(\boldsymbol{r})$ ($l = 1, 2$), respectively. The laser beam was tilted at an angle of ~3.612° and sequentially illuminated different phases spaced 1.44 mm apart. Imaging was captured with an LBTEK STC-MCS1242POE multi-colored area-scan camera featuring $1280 \times 1024$ active pixels with a $5.3\ \mu m \times 5.3\ \mu m$ pixel pitch. Multi-colored generation requires directly combining the light intensities from three shots onto the RGB channels.

# DECLARATIONS

## Availability of data and materials:

The data that support the findings of this study are available from the corresponding author upon reasonable request. The Supporting Information is available free of charge via Springer.

## Competing interests

The authors declare no competing financial interest.

## Funding

This research was supported by the Guangdong Major Project of Basic Research (2025B0303000008); National Natural Science Foundation of China (grant no. 62535008, 62405076, 12404442, 12334016); the Guangdong Basic and Applied Basic Research Foundation (no. 2023A1515110685, 2025A1515011713); the Guangdong Provincial Quantum Science Strategic Initiative (no. GDZX2306002, GDZX2506001); the Shenzhen Science and Technology Program (no. JCYJ20240813113603005, JCYJ20240813104929039, JCYJ20250604145557075, JCYJ20250604141202003). J.H. was also supported by the research funding of Key Laboratory of Photonic Technology for Integrated Sensing and Communication, Ministry of Education, Guangdong University of Technology, Guangzhou. J.G. also acknowledges the support from 1+1+1 CUHK-CUHK(SZ)-GDSTC Joint Collaboration Fund (No. 2025A0505000052, No. 2025A0505000071). Shenzhen Fundamental research projects (no. JCYJ20241202123719025). Q.S. acknowledges the support from Financial Support for Outstanding Scientific and Technological Innovation Talents Training Fund in Shenzhen; Integrated Project of NSFC Joint Fund for Regional Innovation and Development (no. U25A6014); Development Program of China (No. 2024YFB2809200); New Cornerstone Science Foundation through the XPLORER PRIZE.

## Authors’ contributions

J.H. conceived the initial idea. N.C. performed the design and training of the model assisted by F.W., S.W, Y.S, C.Y, G.Q., X.Y., J.L., J.Z., Q.Y, K.C, J.G., S.W., C.H., Y.F., and Q.S.. S.W., N.C., J.H., and F.W. worked on the analysis of the resulting models. F.W., N.C., Y.F., and Y.S. conducted the imaging test. All the authors contributed to the preparation of the manuscript. J.H., K.C., and Q.S. supervised the research.